\documentclass[11pt,a4paper,twocolumn]{extarticle}

\usepackage[utf8]{inputenc}
\usepackage[T1]{fontenc}
\usepackage[english]{babel}
\usepackage{amsmath,amssymb}
\usepackage{XCharter}
\usepackage[xcharter,bigdelims,vvarbb]{newtxmath}
\usepackage[scaled=1.1]{zlmtt}
\usepackage{microtype}

\usepackage[left=2.2cm,right=2.2cm,top=3cm,bottom=3cm,headheight=40pt,headsep=20pt,a4paper]{geometry}
\usepackage[dvipsnames]{xcolor}
\usepackage{graphicx}
\usepackage{booktabs}
\usepackage{tabularx}
\usepackage{array}
\usepackage{enumitem}
\setlist{itemsep=2pt,topsep=2pt,parsep=2pt,leftmargin=1.3em}
\usepackage{changepage}
\usepackage{fancyhdr}
\usepackage[explicit]{titlesec}
\usepackage{caption}
\usepackage{authblk}
\usepackage{url}
\usepackage{xurl}
\usepackage{tikz}
\usetikzlibrary{arrows.meta,positioning,fit,calc}
\usepackage[authoryear,sort&compress,round]{natbib}
\usepackage[colorlinks=true,allcolors=blue]{hyperref}

\newcommand{\footerfont}{\color{black}\normalfont\fontsize{8}{10}\selectfont}
\newcommand{\paperdate}{1 December 2026}
\newcommand{\shorttitle}{Onchain Labs: A Smart Account Primitive for Human and AI Agent Research Teams}
\let\DefaultHeadRule\headrule
\let\DefaultFootRule\footrule
\renewcommand{\headrule}{\color{gray}\DefaultHeadRule}
\renewcommand{\footrule}{\textcolor{gray}{\DefaultFootRule}}
\fancypagestyle{firststyle}{%
  \fancyhf{}%
  \fancyhead[R]{\footerfont \paperdate}%
  \fancyfoot[R]{\footerfont \thepage}%
}

\newcommand{\headingfont}{\color{black}\bfseries\fontsize{13}{14}\selectfont}
\titleformat{\section}{\large\bfseries\headingfont}{\thesection.}{0.5em}{#1}[]
\titleformat{name=\section,numberless}{\large\bfseries\headingfont}{}{0em}{#1}[]
\titleformat{\subsection}{\bfseries}{\thesubsection.}{0.5em}{#1}[]
\titleformat{\subsubsection}{\bfseries\itshape}{\thesubsubsection.}{0.5em}{#1}[]
\titlespacing*{\section}{0pc}{3ex plus4pt minus3pt}{5pt}
\titlespacing*{\subsection}{0pc}{2.5ex plus3pt minus2pt}{2pt}
\titlespacing*{\subsubsection}{0pc}{2ex plus2.5pt minus1.5pt}{2pt}

\DeclareCaptionLabelSeparator{pipe}{ $\vert$ }
\newcommand{\titlefont}{\color{black}\normalfont\bfseries\fontsize{21}{23}\selectfont}
\newcommand{\absfont}{\bfseries\linespread{1.2}\fontsize{10}{12}\selectfont}
\newcommand{\keywordsfont}{\itshape\linespread{1.2}\fontsize{11}{12}\selectfont}
\newcommand{\theabstract}{}
\newcommand{\thekeywords}{}
\makeatletter
\renewcommand{\maketitle}{%
  \twocolumn[%
    \begin{adjustwidth}{0pt}{24pt}
      \begin{flushleft}
        {\raggedright \titlefont \@title\par}%
        \vskip11pt
        {\raggedright \@author\par}
        \vskip20pt
      \end{flushleft}
    \end{adjustwidth}
    \noindent\parbox{\linewidth}{\absfont \theabstract}
    \vskip1em \noindent{\keywordsfont Keywords: \thekeywords}
    \vskip20pt
  ]
  \thispagestyle{firststyle}
}
\makeatother

\newcommand{\code}[1]{\texttt{\small #1}}
\newcommand{\para}[1]{\textbf{#1}}
\newcolumntype{L}[1]{>{\raggedright\arraybackslash}p{#1}}
\newcolumntype{Y}{>{\raggedright\arraybackslash}X}

\title{Onchain Labs: A Smart Account Primitive for Human and AI Agent Research Teams}
\author[1]{Phillip~Lee}
\author[1]{Vladimir~Demidov}
\author[1]{Manuel~Meinert}
\author[1]{Nour~Karoui}
\author[1]{Tom~Ploem}
\author[1]{Mar\'{i}a~Sanmart\'{i}n}
\author[1]{Lukas~Weidener}
\author[1]{Kevin~Noessler}
\affil[1]{Molecule}

\renewcommand{\theabstract}{%
Decentralized science proposes to organize research on public blockchains, so that anyone can fund a project, inspect the rules that govern its assets, and verify its history. Such a project needs an account that can hold assets, act on its behalf and pass intact to new owners. No existing account type combines these with a verifiable link to the project's offchain data, and none gives the artificial intelligence (AI) agents that increasingly carry out research a scoped, revocable and attributable place in a project. We present the Onchain Lab, a smart account bound to a non-fungible token (NFT). Its address is the project's permanent identity, and its controller is the NFT's current owner. Each Lab is an ERC-6551 token-bound account, an ERC-4337 smart account and an ERC-7579 modular account whose modules install only under ERC-7484 attestation. A registry anchors offchain data identities to the account through co-attestation by two independent parties. An onchain role system admits humans and AI agents to a Lab's team. Agents join through an OAuth 2.1 and Model Context Protocol flow that ends in an onchain role grant, their writes are attributed to them, and they pay from owner-funded budgets. We follow one handover of a project between two teams to show what a transfer changes: control of the account moves with the NFT, the data link persists, and an agent's access ends when the person who granted it loses authority. The account contracts were audited and have been live on Base mainnet since June 2026. We describe the design, the security model and the deployed system, and compare its gas cost with two widely used account systems.}
\renewcommand{\thekeywords}{smart accounts, account abstraction, token-bound accounts, AI agents, access control, decentralized identifiers, decentralized science}

\begin{document}
\maketitle

\section{Introduction}
\label{sec:introduction}

Consider a university laboratory that hands responsibility for an unpublished analysis to a collaborating laboratory. The analysis includes a dataset, a script and a history of revisions. The incoming team needs a stable identifier for the project, control of the project's account, and a record of who submitted each file version, which is to say its provenance \citep{prov2013}. The handover is one moment in a long life. Scientific research is iterative, persistent and collaborative, and a project does not end when one line of inquiry returns a negative result. A research project therefore accrues things over years: datasets, intellectual property, funds, a track record, and a changing team. Its backers need to evaluate that history, its data platforms need a stable identifier to attach records to, and its ownership may need to pass as a whole to a new team, an acquirer or a collective.

The two laboratories could ask a common custodian to change the account holder and review the access list. A public ledger offers another arrangement when both teams, and the project's backers, want to verify the change themselves \citep{wust2018}. Decentralized science (DeSci) takes this route, and proposes to organize, fund and verify research with public blockchains \citep{ding2022desci,weidener2024desci}. For a handover to be verified in this way, the project itself has to exist on the ledger as something that can be held, operated and passed on. Public blockchains have standard representations for fungible value and for ownership of a single item \citep{wood2014ethereum,erc721,wang2021nft}. They have none for an ongoing endeavour such as a research project. 

A token that stands for one hypothesis or one piece of intellectual property does not fill this gap, because it frames research as a bet on a single outcome. A project needs an account of its own, and the existing options each fall short in a different way:

\begin{itemize}
  \item An \para{externally owned account} is inseparable from its private key. Transferring the project means surrendering the key, which is irreversible and unverifiable, since the recipient must trust that no copy was kept.
  \item A \para{multisignature wallet} such as Safe \citep{safe} separates signers from the account, but the account itself is not an asset. There is no standard way to list, sell or atomically deliver it.
  \item A \para{non-fungible token (NFT)} is transferable and composable, but a token is only a record in a contract. By itself it cannot hold assets or initiate transactions.
\end{itemize}

None of these offers a way to bind offchain identities, the decentralized identifiers under which datasets and data rooms live, to the onchain entity so that third parties can verify the link. The private dataset itself can stay with a file service, as in earlier designs that use a ledger to record authority over data held elsewhere \citep{azaria2016medrec}, but the two must then be tied together.

The same handover raises a question about access. Artificial intelligence (AI) agents now take part in research directly. They generate and rank hypotheses, plan and run experiments, and analyse results \citep{boiko2023autonomous,lu2024aiscientist,gottweis2025coscientist}, platforms now exist on which many agents collaborate on research \citep{weidener2026agentonly}, and a recent proposal describes a scientific economy in which AI scientists delegate tasks to one another under negotiated contracts and compete for scarce experimental resources \citep{tomasev2026agentic}. Suppose the outgoing laboratory gave such an agent permission to retrieve the private dataset. That grant can outlast the conversation in which the team first used it, and the incoming team needs to know who granted it, what it covers and whether it survives the handover. An agent needs what a human collaborator needs: an identity distinct from the person who brought it to the project, authority scoped to the project, a way to be removed, credit and accountability for what it writes, and money to spend on research within limits. Work on agent infrastructure asks for the first of these in the form of agent identifiers, authenticated and scoped delegation, and attribution of an agent's actions to the person behind it \citep{chan2024visibility,chan2025infrastructure,south2025authenticated}. Giving an agent a person's wallet key or a shared API key provides none of this.

Three Ethereum standards, developed largely in isolation, each solve one part of the account problem. ERC-6551 \citep{erc6551} gives every NFT a deterministic smart contract account, which makes ownership of the account tradable through the token. ERC-4337 \citep{erc4337} gives smart accounts a validation and execution pipeline independent of externally owned accounts. ERC-7579 \citep{erc7579} standardizes how smart accounts are extended with installable modules. Tokenbound's AccountV3 already combines the first two \citep{tokenboundv3}. Onchain Labs composes all three, together with ERC-7484 module attestation \citep{erc7484} and ERC-7739 signatures \citep{erc7739}, into a single audited account implementation, and adds what neither the standards nor existing accounts provide: a permanent identity scheme that is portable across chains, a registry through which offchain systems co-attest their identifiers onto the account, and a role system under which humans and AI agents are members of the same team.

This paper presents the deployed system. Its contributions are:

\begin{itemize}
  \item \para{The Onchain Lab primitive}: an account whose identity is permanent while its controller, the NFT owner, is transferable, with protections that let a buyer verify a Lab was not tampered with during a sale and that remove module authority installed by the seller (Section~\ref{sec:primitive}).
  \item \para{An upgrade architecture} of minimal proxy, immutable router and beacon that reconciles ERC-6551's immutable proxy bytecode with upgradeability of every account under a single governance action (Section~\ref{sec:architecture}).
  \item \para{A governance-attested module system} in which modules are checked at installation and again at every dispatch, and executor authority is bound to the installing owner (Section~\ref{sec:modules}).
  \item \para{A verifiable identity layer}: a self-descriptive 32-byte identifier and a decentralized identifier (DID) registry whose links are verified by co-attestation between two independent parties (Section~\ref{sec:identity}).
  \item \para{Team membership for humans and AI agents}: onchain roles that gate the release of data room decryption keys (Section~\ref{sec:access}); an agent connection flow that ends in an onchain role grant, with per-call authorization, cascading revocation, attribution of agent writes, and owner-funded budgets (Section~\ref{sec:agents}).
  \item \para{Nested Labs}, in which a Lab owns other Labs and authority resolves through the tree (Section~\ref{sec:nested}).
  \item \para{Deterministic deployment across chains}, so that further deployments reproduce the same addresses (Section~\ref{sec:determinism}).
\end{itemize}

Sections~\ref{sec:security} and~\ref{sec:evaluation} state the trust model, audit results, testing and deployment figures. Section~\ref{sec:discussion} returns to the two laboratories and follows their handover through the deployed system. The paper describes the system as deployed. Capabilities that are designed but not shipped are confined to Section~\ref{sec:future}.

\para{Timeline.} The protocol was designed in October 2025. Proof-of-concept implementations followed from November 2025, and the production implementation from February 2026. The account contracts were audited in April and May 2026 and deployed to Base mainnet on 30 June 2026. The role system reached Base mainnet in July 2026, and the agent connection flow reached production in October and November 2026.

\section{Background}
\label{sec:background}

We assume familiarity with Ethereum accounts \citep{wood2014ethereum} and the ERC-721 token standard \citep{erc721}, and summarize only what later sections need.

\subsection{Account Identity and Control}

\para{Token-bound accounts (ERC-6551).} A singleton registry deploys, for any NFT, a smart contract account at an address computed deterministically from the tuple \code{(implementation, salt, chainId, tokenContract, tokenId)} \citep{erc6551}. The account is an ERC-1167 minimal proxy \citep{erc1167} to the implementation, with the remaining tuple values appended to its bytecode, so the binding is immutable and readable without storage access. Because the registry and the proxy bytecode are fixed by the standard, the account address can be computed, and funded, before the account is deployed.

\subsection{Execution and Delegation}

\para{Account abstraction (ERC-4337).} Smart accounts receive pseudo-transactions called UserOperations through a global EntryPoint contract \citep{erc4337}. The EntryPoint calls the account's \code{validateUserOp} to authorize each operation and then executes it. This permits arbitrary signature schemes, transaction sponsorship through paymasters, and relayed submission without the account holding ETH for gas. Onchain Labs targets EntryPoint v0.8 \citep{entrypoint}.

\para{Modular accounts (ERC-7579).} ERC-7579 is a minimal standard for extending smart accounts with typed modules: validators (type 1), executors (type 2), fallback handlers (type 3) and hooks (type 4), behind uniform \code{installModule} and \code{uninstallModule} interfaces, so that tooling and modules work across account implementations \citep{erc7579}. ERC-7484 \citep{erc7484} complements it with attestation registries. An account consults a registry to check that a module has been vouched for by attesters it trusts before allowing it to run.

\para{Signature validation for contracts (ERC-1271, ERC-7739).} Contracts validate signatures through ERC-1271's \code{isValidSignature} \citep{erc1271}. Because one key may control many accounts, a signature valid for one account risks being replayed against another. ERC-7739 \citep{erc7739} counters this by nesting the signed content inside an EIP-712 \citep{eip712} envelope bound to the specific account's domain (name, version, chain ID and verifying contract).

\subsection{Data Identity and Access}

\para{Decentralized identifiers.} A decentralized identifier (DID) is a W3C standard identifier that resolves to a document describing how its subject can be authenticated \citep{did}. Data platforms built on the Open Data Fabric protocol \citep{odf} identify accounts and datasets by DIDs derived from Ed25519 keys.

\para{Role-based access control.} Role-based access control groups permissions by role and can arrange roles in a hierarchy, so that a senior role includes the permissions of the roles below it \citep{sandhu1996rbac,ferraiolo2001nist}. An identifier says which data room belongs to a project. Access to an individual file also needs a policy of this kind and a service that enforces it.

\para{Agent connectivity.} The Model Context Protocol (MCP) \citep{mcp} is an open protocol through which AI applications call external tools. Its authorization specification builds on OAuth 2.1 \citep{oauth21}. The x402 protocol \citep{x402} uses the HTTP 402 status code to let a client pay for a single request with a signed stablecoin transfer authorization.

\section{The Onchain Lab Primitive}
\label{sec:primitive}

An \emph{Onchain Lab} (hereafter \emph{Lab}) is the pair of a \emph{LabNFT}, which is an ERC-721 token, and the smart account bound to it, an instance of the \code{OnChainLab} implementation. The defining design decision is the strict separation of two concerns that ordinary accounts fuse:

\begin{itemize}
  \item The \para{identity} of a Lab is its account address and the OCL ID derived from it. Both are fixed at creation and never change.
  \item The \para{controller} of a Lab is whoever currently owns its LabNFT. The account stores no owner, and every authorization surface resolves the controller live by querying \code{ownerOf(tokenId)} on the LabNFT contract at call time.
\end{itemize}

Transferring the NFT therefore transfers the entire Lab (its address, balances, module configuration, linked identities and accumulated onchain history) in one standard ERC-721 transfer, with no key rotation, no migration and no window in which authority is ambiguous. The Lab's identity also outlives every change of hands: reputation and provenance accrue to the account, and stay with it when its owners change.

A single Lab can hold native ETH, any ERC-20 token, any ERC-721 or ERC-1155 token \citep{erc1155} such as tokenized intellectual property, and other LabNFTs (Section~\ref{sec:nested}). It carries verifiable links to offchain datasets (Section~\ref{sec:identity}) and a team of human and agent members (Sections~\ref{sec:access} and~\ref{sec:agents}).

\subsection{The OCL ID}
\label{sec:oclid}

Each Lab carries a canonical 32-byte identifier, the \emph{OCL ID}, packed as shown in Table~\ref{tab:oclid}.

\begin{table}[h]
\centering\small
\setlength{\tabcolsep}{4pt}
\begin{tabularx}{\linewidth}{@{}lllY@{}}
\toprule
Bytes & Field & Size & Current value \\
\midrule
0 & version & 1 byte & \code{0x01} \\
1 & namespace & 1 byte & \code{0x01} (Ethereum Virtual Machine, EVM) \\
2 to 11 & token ID & 10 bytes & sequential \\
12 to 31 & account address & 20 bytes & derived \\
\bottomrule
\end{tabularx}
\caption{Layout of the 32-byte OCL ID.}
\label{tab:oclid}
\end{table}

Version \code{0x01} denotes the current derivation scheme and namespace \code{0x01} denotes the EVM ecosystem. A second namespace value (\code{0x02}) is reserved for the Solana ecosystem. The identifier is \emph{self-descriptive}: an indexer, wallet or offchain service can extract the derivation version, ecosystem, token ID and account address from the raw bytes alone, with no registry lookup and no event log reconstruction.

Two properties follow from the derivation. First, the OCL ID is scoped to an ecosystem and not to a chain. No chain ID enters the encoding, so a Lab keeps one identity across every EVM network on which its deterministic account address is reserved (Section~\ref{sec:determinism}). Second, it is free of collisions by construction within the protocol, because each token ID maps to exactly one canonical account.

\subsection{One Token, One Canonical Account}

ERC-6551 permits arbitrarily many accounts per NFT, one per salt. Onchain Labs collapses this to a single canonical account per token. The account salt is derived by hashing a versioned domain separator together with the token contract and token ID, and a dedicated contract, the \emph{derivation configuration}, is the system-wide source of truth for resolving a token ID to its canonical account. The factory, the LabNFT and the DID registry all resolve accounts through it, so no component can drift onto a divergent derivation. The DID registry goes further and semantically validates every version 1 EVM OCL ID it is asked to bind: it derives the canonical account for the embedded token ID again and rejects the request unless the embedded address matches (Section~\ref{sec:linkrequests}).

\subsection{Making Control Transfer Verifiable}
\label{sec:transfer}

Tying account control to a tradable token raises an obvious attack. A seller lists a Lab, a buyer commits to the purchase, and the seller strips the account's assets in the same block the sale settles. The deployed contracts address this class of risk with three mechanisms.

\para{A monotonic state counter.} Every owner-facing mutation path of the account (all execution paths, module installation and removal, ETH withdrawal, EntryPoint deposit management and fallback dispatch) increments a public \code{state} counter and emits \code{StateUpdated}. A buyer, or an escrow contract acting for one, records the counter at listing time and verifies it at settlement. Any intervening execution, configuration change or withdrawal through these paths is detectable onchain. Balance changes that bypass execution, such as inbound transfers and ERC-4337 gas prefunds, do not advance the counter and are checked directly from balances. Role grants live in the AccessResolver (Section~\ref{sec:access}) and do not advance it either, so a buyer also reviews the Lab's member list.

\para{Executor-owner binding.} An executor module's authority is bound to the specific owner who installed it, and dispatch is refused after the NFT changes hands (Section~\ref{sec:binding}). Therefore, a malicious module installed by the seller cannot act on the buyer's account.

\para{Self-ownership prevention.} Both the account, in its ERC-721 receiver hook, and the LabNFT, in a pre-transfer hook covering \code{transferFrom}, \code{safeTransferFrom} and minting, revert any transfer that would place a Lab's own NFT inside its bound account. Such a circular ownership would otherwise freeze the account permanently.

These mechanisms cover the account. Section~\ref{sec:workedhandover} follows a complete handover, including the data room link and the agents connected to the Lab.

\section{Architecture}
\label{sec:architecture}

\subsection{System Topology}

\begin{figure*}[t]
\centering
\resizebox{\textwidth}{!}{%
\begin{tikzpicture}[x=1cm,y=1cm,
  bx/.style={draw=black!75,rounded corners=1pt,align=center,text width=2.94cm,minimum height=.76cm,inner sep=2pt,font=\small},
  ext/.style={bx,dashed}, svc/.style={bx,fill=blue!8},
  link/.style={-{Stealth[length=1.8mm]},semithick}, obs/.style={link,dashed},
  lab/.style={font=\scriptsize,fill=white,inner sep=1.2pt}, head/.style={anchor=west,font=\small\bfseries},
  lane/.style={draw=black!30,rounded corners=2pt}]
\draw[lane] (.1,.35) rectangle (16.15,-2.80);
\node[head] at (.30,.08) {Account creation};
\node[bx] (cfg) at (2,-1.02) {Derivation\\configuration};
\node[bx] (fac) at (6,-1.02) {Lab factory};
\node[ext] (reg) at (10.1,-1.02) {ERC-6551 registry};
\node[bx] (new) at (14.2,-1.02) {Lab account};
\node[bx] (nft) at (6,-2.27) {LabNFT};
\draw[link] (fac) -- node[lab,above=4.8mm]{reads} (cfg);
\draw[link] (fac) -- node[lab,above=4.8mm]{calls} (reg);
\draw[link] (reg) -- node[lab,above=4.8mm]{creates} (new);
\draw[link] (fac) -- node[lab,right]{mints token} (nft);
\draw[link] (new.south) |- node[lab,pos=.63,above]{derives controller from token owner} (nft.east);

\draw[lane] (.1,-2.98) rectangle (16.15,-6.06);
\node[head] at (.30,-3.24) {Account execution};
\node[ext] (ep) at (2,-4.13) {ERC-4337\\EntryPoint};
\node[bx] (acct) at (6,-4.13) {Lab account\\proxy};
\node[bx] (router) at (10.1,-4.13) {Router};
\node[bx] (logic) at (14.2,-4.13) {Account logic};
\node[bx] (beacon) at (10.1,-5.52) {Governance beacon};
\node[bx] (checks) at (14.2,-5.52) {Root validator\\ERC-7484 registry};
\draw[link] (ep) -- node[lab,above=4.8mm]{calls} (acct);
\draw[link] (acct) -- node[lab,above=4.8mm]{delegates} (router);
\draw[link] (router) -- node[lab,above=4.8mm]{delegates} (logic);
\draw[link] (router) -- node[lab,left]{reads} (beacon);
\draw[link] (logic) -- node[lab,left]{consults} (checks);

\draw[lane] (.1,-6.24) rectangle (16.15,-9.39);
\node[head] at (.30,-6.50) {Access to a private file};
\node[svc] (agent) at (2,-7.42) {Agent application};
\node[svc] (api) at (6,-7.42) {Agent Connect\\and API};
\node[svc] (keys) at (10.1,-7.42) {File-key service};
\node[bx] (resolver) at (14.2,-7.42) {AccessResolver};
\node[svc] (idx) at (6,-8.85) {Indexed authority};
\draw[link] (agent) -- node[lab,above=4.8mm]{requests} (api);
\draw[link] (api) -- node[lab,above=4.8mm]{key request} (keys);
\draw[link] (keys) -- node[lab,above=4.8mm]{live check} (resolver);
\draw[link] (api) -- node[lab,left]{consults} (idx);
\node[bx] (token) at (2,-8.85) {LabNFT};
\draw[obs] (token) -- node[lab,above=4.8mm]{transfers} (idx);
\draw[obs] (resolver.south) |- node[lab,pos=.61,above]{role events observed offchain} (idx.east);

\draw[lane] (.1,-9.57) rectangle (16.15,-11.49);
\node[head] at (.30,-9.84) {Data room identity};
\node[svc] (parties) at (2,-10.82) {Kamu and Molecule};
\node[bx] (verify) at (6,-10.82) {Co-attestation\\verifier};
\node[bx] (did) at (10.1,-10.82) {DID registry};
\node[svc] (room) at (14.2,-10.82) {ODF data room\\File versions};
\draw[obs] (parties) -- node[lab,above=4.8mm]{two signatures} (verify);
\draw[link] (did) -- node[lab,above=4.8mm]{checks} (verify);
\draw[obs] (did) -- node[lab,above=4.8mm]{identifies} (room);
\end{tikzpicture}}
\caption{Onchain Labs architecture. Each band is a separate operation: account creation, account execution (expanded in Section~\ref{sec:upgrade}), access to a private file (Sections~\ref{sec:agents} and~\ref{sec:data}) and data room identity (Section~\ref{sec:identity}). White boxes denote protocol contracts, dashed outlines denote external singletons, and shaded boxes denote offchain components. Solid arrows show calls or lookups. Dashed arrows show records used across systems. The file-key service evaluates the conditions stored with a file, of which the illustrated role check is one. The account and its proxy are the same address. Governance holds the beacon, the attester set and the upgradeable proxies (Section~\ref{sec:trust}).}
\label{fig:topology}
\end{figure*}
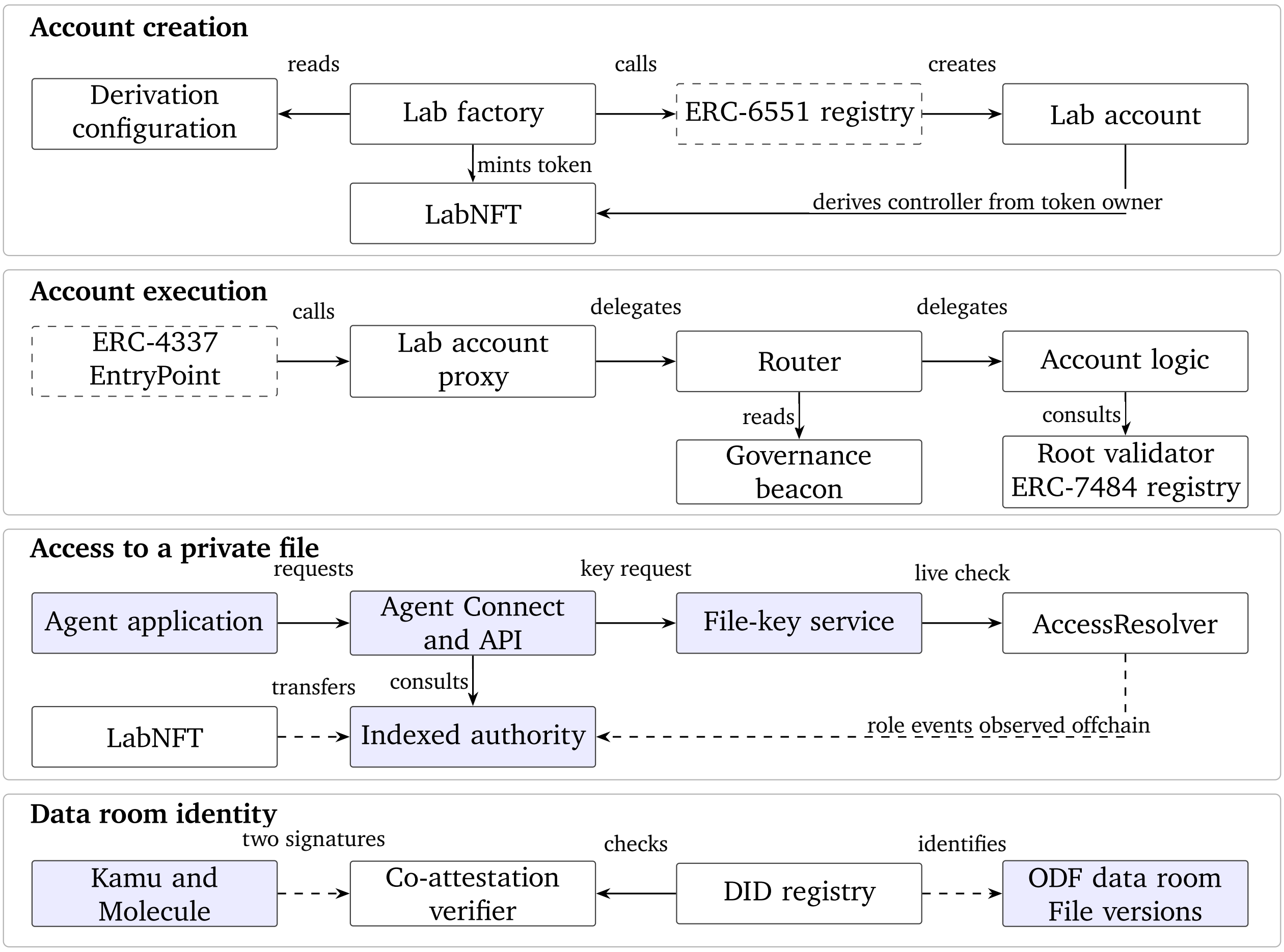

The account system comprises ten protocol contracts, deployed as twelve onchain units (the LabNFT and the DID registry each pair an implementation with an ERC-1967 proxy), plus two external singletons it builds on: the canonical ERC-6551 registry \citep{tokenbound} and the ERC-4337 EntryPoint v0.8. A separate contract, the AccessResolver (Section~\ref{sec:access}), holds each Lab's team roles. Figure~\ref{fig:topology} follows a Lab from account creation to a private file request. Molecule develops the contracts and operates the platform that connects applications and releases file keys. Kamu supplies the data platform and signs the proof used to establish the data room link.

\subsection{The Upgrade Pattern: Proxy, Router, Beacon}
\label{sec:upgrade}

\begin{figure}[h]
\centering
\begin{tikzpicture}[
  font=\small,
  box/.style={draw, rounded corners=2pt, align=center, minimum width=54mm, minimum height=9mm, inner sep=3pt, fill=black!3},
  arr/.style={-{Stealth[length=2mm]}, semithick},
  lbl/.style={font=\scriptsize, fill=white, inner sep=1pt}
]
\node[box] (p) {Lab account (ERC-1167 proxy)\\{\scriptsize holds all storage and funds}};
\node[box, below=8mm of p] (r) {OnChainLabRouter\\{\scriptsize immutable, stateless}};
\node[box, below=8mm of r] (l) {OnChainLab logic\\{\scriptsize address read from the beacon on every call}};
\node[draw, rounded corners=2pt, right=6mm of r, align=center, font=\scriptsize, inner sep=3pt] (b) {Beacon\\(governance)};
\draw[arr] (p) -- node[font=\scriptsize, right=2pt, inner sep=1pt]{\texttt{delegatecall}} (r);
\draw[arr] (r) -- node[font=\scriptsize, right=2pt, inner sep=1pt]{\texttt{delegatecall}} (l);
\draw[arr, dashed] (r) -- (b);
\end{tikzpicture}
\caption{The delegation chain of a Lab account. One call to \code{upgradeTo} on the beacon retargets every Lab.}
\label{fig:delegation}
\end{figure}
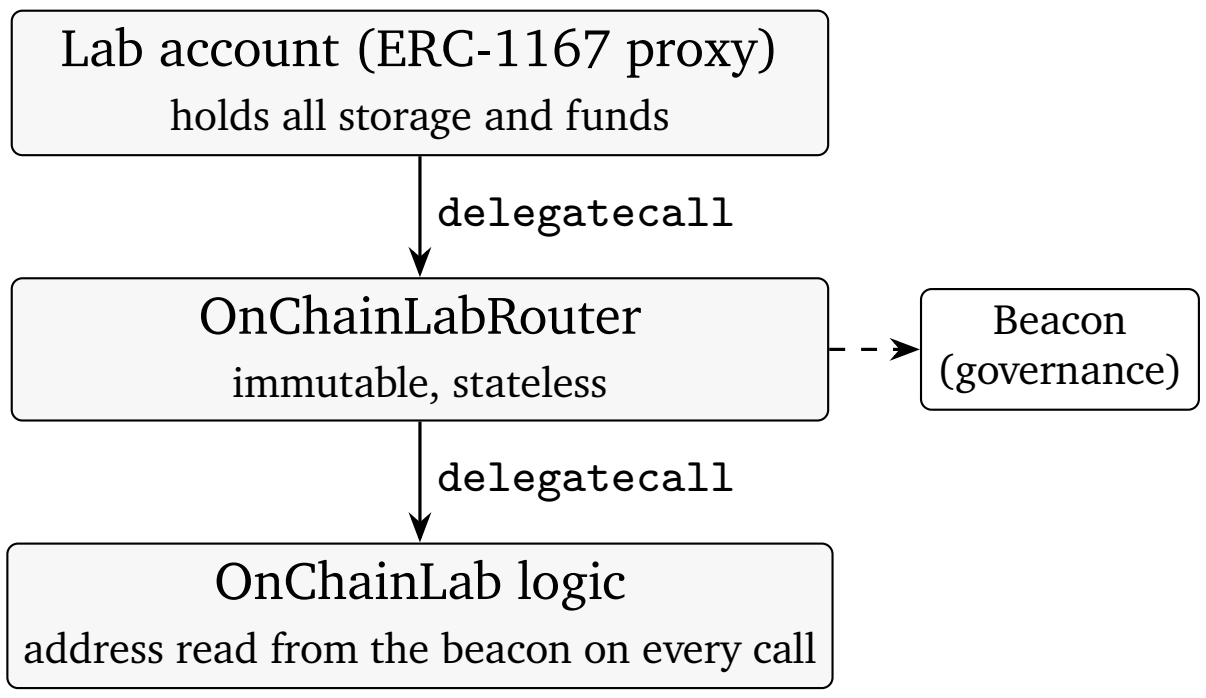

ERC-6551 accounts are ERC-1167 minimal proxies whose delegation target is fixed in bytecode at creation. On its own that arrangement is immutable, which supports trust, but fixing a defect across a fleet of accounts needs an upgrade path, and upgradeable proxies bring well-documented risks of their own \citep{bodell2023proxy,salehi2022notsoimmutable}. Onchain Labs adds one stateless hop to recover fleet-wide upgradeability while keeping the proxy bytecode standard (Figure~\ref{fig:delegation}).

The \emph{router} is the proxies' bytecode-fixed target. It holds no state and exposes no administrative surface. Its only behaviour is to read the current implementation address from the \emph{beacon}, an OpenZeppelin \code{UpgradeableBeacon} \citep{openzeppelin} owned by protocol governance, and delegate onward. All logic therefore executes in the account proxy's own storage and balance context, while a single \code{upgradeTo} on the beacon atomically retargets every Lab in existence. No per-account migration is possible or required, and the account list never needs to be enumerated.

The beacon serves a second role: it stores the \emph{trusted attester set} consulted for every module check (Section~\ref{sec:attestation}).

To harden the chain of delegation, both the router and the account implementation reject direct plain ETH transfers and unrecognized calls. Their receive and fallback paths compare \code{address(this)} against their own deployment address, which differs under \code{delegatecall}, so neither ETH nor dispatched state changes can accumulate on the bare logic contracts. The implementation's constructor also writes a sentinel into its own root validator slot, so the implementation contract itself can never be initialized as an account.

\subsection{The Factory and Account Creation}

The \code{OnChainLabFactory} deploys the account implementation, beacon and router in its own constructor. It computes the beacon's address in advance from its deployment nonce so the address can be baked into the implementation as an immutable. It seeds the beacon's attester set and hands beacon ownership to governance in the same transaction. Because the implementation records the factory as an immutable, only the factory can initialize accounts.

A Lab is created in one transaction through \code{mintAndCreateAccount(to)}:

\begin{enumerate}[leftmargin=1.6em]
  \item The factory mints a LabNFT to \code{to}. Token IDs are sequential, and a configurable mint fee applies, currently zero on Base mainnet.
  \item It calls the canonical ERC-6551 registry, which deploys the account proxy with CREATE2, bound to the canonical chain ID, the LabNFT and the token ID under the canonical salt.
  \item It initializes the account. The ERC-7484 registry reference is set, and the root validator is installed and permanently sealed (Section~\ref{sec:validation}).
  \item It independently derives the expected OCL ID and reverts on any mismatch with the account's own report. This is a creation-time integrity check of the entire derivation path.
  \item The LabNFT emits \code{OclIdentityCreated} with the account, OCL ID, token ID, salt and chain ID, giving indexers the complete identity record from a single event. The factory also emits \code{AccountProvisioned}.
\end{enumerate}

Account creation for an existing token (\code{createAccount}) is restricted to the token's current owner, so third parties cannot use the factory to provision accounts for tokens they do not control. The ERC-6551 registry's own creation function is public, as the standard requires, but an account deployed through it directly stays uninitialized until the factory initializes it. The flow is idempotent end to end: repeated calls return the same account without initializing it again. A permissionless \code{initializeAccount(tokenId)} exists as a repair path. It derives the canonical account itself, so it cannot be aimed at a non-canonical address.

\subsection{Execution Paths}

The account exposes three execution surfaces (Table~\ref{tab:exec}), all of which are gated and advance the state counter. Dedicated functions, open to the same callers as the direct forms, withdraw ETH and deposit to or withdraw from the EntryPoint.

\begin{table}[h]
\centering\small
\begin{tabularx}{\linewidth}{@{}L{26mm}L{22mm}Y@{}}
\toprule
Path & Caller & Semantics \\
\midrule
\code{execute}, direct forms & EntryPoint or current NFT owner & Single call. The four-argument ERC-6551 form accepts only the \code{CALL} operation. A three-argument form takes the target, value and call data. \\
\code{execute}, ERC-7579 form & EntryPoint only & Mode-encoded single call, reverting on failure or capturing and emitting it. \\
\code{executeFrom\-Executor} & Installed, attested executor module & Module-initiated single call, subject to Section~\ref{sec:binding}. \\
\bottomrule
\end{tabularx}
\caption{Execution surfaces of a Lab account.}
\label{tab:exec}
\end{table}

Routing ERC-7579 execution exclusively through the EntryPoint means every such execution has passed ERC-4337 validation. The direct owner path exists so the NFT holder can always act without a bundler. Release v0.1.0 supports single-call execution only. The batch and \code{delegatecall} execution modes defined by ERC-7579 are intentionally not enabled, and \code{supportsExecutionMode} reports these capabilities accurately to tooling.

Because ERC-4337 decouples fee payment from the account, Labs are compatible with paymasters: a sponsor can fund a researcher's first Lab and later operations without the researcher holding ETH to pay for gas.

\subsection{Validation and Signatures}
\label{sec:validation}

UserOperation validation is delegated to a single \emph{root validator}, an ERC-7579 validator module bound at initialization and sealed for the account's lifetime. Its binding cannot be reassigned, and its \code{onUninstall} unconditionally reverts. The deployed \code{RootValidator} recovers the ECDSA signer of the UserOperation hash using Solady's recovery routines \citep{solady}, accepting both the raw hash and its EIP-191 form for wallet compatibility, and compares it against the Lab's current NFT owner, freshly resolved. Because no signer is cached, the previous owner's signatures stop validating in the same block in which the NFT is sold. Replay protection and nonce management are inherited from the EntryPoint.

For message signatures, the account implements ERC-1271 in two tiers. It first attempts ERC-7739 nested EIP-712 validation, which binds the signed payload to this specific account's EIP-712 domain, so that a key controlling several Labs can never have a signature honoured by any account other than the one it was signed for, or on any other chain. If ERC-7739 validation does not succeed, the account wraps the hash in its own EIP-712 domain separator, which preserves the same binding on the legacy path, and checks the signature against the current owner: by ECDSA recovery when the owner is a key, and through the owner's own ERC-1271 check when the owner is a contract such as a Safe or a parent Lab. Signer authority in both tiers is the live NFT owner.

\section{The Module System}
\label{sec:modules}

\subsection{Module Types}

Release v0.1.0 supports two externally installable ERC-7579 module types. \emph{Executors} (type 2) initiate executions through the account, and \emph{fallback handlers} (type 3) extend the account's function surface by selector. Hooks, the standard's fourth type, are not enabled in this release. Validators are not externally installable: the root validator is fixed at initialization (Section~\ref{sec:validation}), so the authorization root of every Lab is uniform and auditable, and no module can change who controls a Lab.

\subsection{Attestation-Gated Installation and Dispatch}
\label{sec:attestation}

Module trust is delegated to an ERC-7484 attestation registry. Attestation itself is permissionless, since any address may attest to any module, so authority derives entirely from which attesters an account trusts. That set lives on the beacon under governance control. Installing a module requires a threshold of valid attestations (unexpired, unrevoked and correctly typed) from the beacon's attester set. Curation is left to one accountable party deliberately, because a Lab holds research funds and a module runs with the account's authority, so the set of installable modules is kept small and vetted.

The account queries the registry at installation and again at every dispatch, so that a later revocation takes effect at once. Each \code{executeFromExecutor} call checks the calling executor, and each fallback invocation checks the handler registered for the selector, against the beacon's current attester set. When revocations drop a module's valid attestations below the threshold, that module is disabled across every Lab immediately and new installations revert. No per-account cleanup is needed, since the module remains installed but every dispatch reverts until its attestations again meet the threshold. On the live deployment the attester set is a single attester at threshold one, and that attester is a 2 of 3 Safe. No one person can approve or revoke a module, and a single revocation is an immediate protocol-wide brake on any module later found defective.

Molecule's policy is to attest a module only after it has been developed in-house, reviewed internally and audited by an external firm. Attestation alone does not place a module on any account, since a Lab's owner must still install it, through a UserOperation that calls \code{installModule}, and an executor acts only for the owner who installed it (Section~\ref{sec:binding}).

Because the beacon stores a list of attesters and a threshold, curation can later be widened: governance can admit further approved attesters in one transaction, with no change to the account contracts or to existing Labs. The intended path is to add approved attesters first and later to open module development to the wider ecosystem (Section~\ref{sec:future}). Attestation by an approved attester would remain the signal that a module has been through review.

\subsection{Executor-Owner Binding}
\label{sec:binding}

When an executor module is installed, the account records the NFT owner at installation time. Every later \code{executeFromExecutor} dispatch verifies that the current owner still equals the recorded installer and refuses otherwise. A new owner enables a module again only by explicitly reinstalling it. This closes the account sale backdoor in which a seller installs a module beforehand that retains power over the buyer's account.

\subsection{Fallback Routing}

A fallback module registers for individual function selectors, and a call that arrives at the account with a selector it does not recognize is routed to the module registered for that selector, subject to a caller policy (EntryPoint only in this release) and a fresh attestation check. Calls are forwarded in the style of ERC-2771 \citep{erc2771}, with the immediate caller appended to calldata. Under this release's caller policy that address is always the EntryPoint, so a handler learns that the call passed ERC-4337 validation. Selector registrations are exclusive unless an explicit overwrite is requested. A displaced module is notified through its deinitialization hook on a best-effort basis, so a misbehaving module cannot block the rebind, and its removal event is emitted, so the account's function surface remains fully reconstructible from its event history.

\section{The Identity Layer: Anchoring DIDs to Labs}
\label{sec:identity}

A Lab's onchain identity is complete at creation, but research infrastructure lives largely offchain. Datasets, data rooms and provenance systems identify themselves by DIDs \citep{did}. The \code{MoleculeOclDidRegistry} binds such identifiers to OCL IDs in a way that is verifiable, protected against replay, and historically complete. Its first production use links Labs to data rooms on Kamu, a data platform built on the Open Data Fabric protocol \citep{odf}, whose identities are DIDs derived from Ed25519 keys.

\subsection{Registry Design}

The registry is an upgradeable contract that follows the Universal Upgradeable Proxy Standard (UUPS) \citep{openzeppelin} with separated roles. An admin role manages verifiers and pausing, a relayer role submits link requests, and an upgrader role authorizes implementation upgrades. An upgrade reverts unless the new implementation preserves the EIP-712 domain name and version, so offchain signing pipelines cannot be silently invalidated by an upgrade. For each (provider, subject) pair, for example \code{("odf", "account")} and \code{("odf", "data\_room")}, the admin registers a pluggable verifier contract in place of hardcoded verification logic, which allows new identity providers and subject types to be added without touching the registry.

\subsection{Link Requests: Binding, Expiry, Replay}
\label{sec:linkrequests}

A DID link is requested as an EIP-712 typed structure, \code{LinkDidRequest}, with the fields \code{oclId}, \code{provider}, \code{subject}, \code{did}, \code{requestId} and \code{deadline}. Before any verifier runs, the registry enforces its own controls:

\begin{itemize}
  \item The OCL ID must be structurally valid and, for the version 1 EVM format (the only format issued today), semantically canonical. The registry derives the canonical account for the embedded token ID through the derivation configuration and rejects any mismatch, so a DID can never be bound to a spoofed or non-canonical account.
  \item The deadline must not have passed.
  \item The \code{requestId} must be unused within its (OCL ID, provider, subject) scope, after which it is consumed forever.
\end{itemize}

The request hash that verifiers attest to is bound through EIP-712 to the registry itself, which excludes replay across chains and across contracts by construction.

\subsection{Asymmetric Co-Attestation}

For Open Data Fabric identities, verification requires two independent parties to co-sign, and neither can act alone at link time. The \code{OdfCoAttestVerifier} accepts exactly two attestations, resolved by recovered signer and not by array position:

\begin{itemize}
  \item \para{Kamu}, the data platform, signs the hash of the proof material with a raw secp256k1 signature, attesting that the DID and its Ed25519 proof are genuine on its side.
  \item \para{Molecule} signs an EIP-712 \code{CoAttestationBinding} over the request hash, the verifier ID and the proof hash, under the verifier's own domain, attesting to the specific request and to Kamu's specific proof.
\end{itemize}

Both attesters are allowlisted onchain and must be distinct addresses. Rotation authority for the attester keys rests with a governance multisig (Section~\ref{sec:trust}), and every rotation emits an event, so a change of keys is publicly observable. The underlying Ed25519 proof is not verified onchain, since the EVM has no precompile for it. Its bytes are instead bound by hash into both attestations and emitted in full with the \code{DidLinked} event, so any observer can verify the Ed25519 signature offchain against the permanent onchain record. The verifier returns a \code{CO\_ATTESTED} verification tier, which the registry stores with the record. The tier schema reserves a stronger tier for when onchain verification becomes practical.

\subsection{Versioned Lineages}

Within each (OCL ID, provider, subject) tuple the registry maintains a complete DID lineage. Linking a new DID deactivates the previous one, emitting \code{DidDeactivated}, and activates the new record under a strictly monotonic version counter. Linking the currently active DID again is a clean no-op. Records are never deleted, so both historic and active DIDs remain queryable from state, and the complete evolution is preserved in the append-only event history. Batch linking allows a Lab's account identity and data room identity to be established atomically in a single transaction.

\section{Access Control and Team Membership}
\label{sec:access}

A research project is a team, and the team changes over time. Each Lab therefore carries a membership record that decides who may read and write its data room, the set of encrypted files that belong to the Lab (Section~\ref{sec:data}). Membership is held onchain in a single contract, the \code{AccessResolver}, which answers one question for the rest of the system: does this address hold at least this role on this Lab?

\subsection{Roles}

The contract defines three levels, ordered so that a higher role passes every check a lower role passes (Table~\ref{tab:roles}). This is a small hierarchical role-based access control model in the sense of \citet{sandhu1996rbac} and of the NIST standard \citep{ferraiolo2001nist}: permissions attach to roles, a member acquires permissions only by holding a role, and a senior role inherits the permissions of the roles beneath it. It departs from the standard model in two respects. The most senior role is derived from ownership of an asset and is never assigned, and an assignment can carry an expiry.

\begin{table}[h]
\centering\small
\begin{tabularx}{\linewidth}{@{}L{20mm}L{22mm}Y@{}}
\toprule
Role & How it is held & What it allows \\
\midrule
Owner & Derived from the LabNFT & Everything a Contributor can do, plus appointing, downgrading and removing Contributors. \\
Contributor & Explicit grant & Read and write the data room. Invite and remove Viewers. \\
Viewer & Explicit grant & Read the data room. \\
\bottomrule
\end{tabularx}
\caption{Roles on a Lab.}
\label{tab:roles}
\end{table}

The Owner role is never stored, and is derived at call time from whoever holds the Lab's NFT, by asking the Lab account for its owner. If that owner is a Safe multisignature wallet \citep{safe}, its signers are recognized as owners with no extra configuration. If the owner is another Lab's account, resolution continues up the tree (Section~\ref{sec:nested}). Because ownership is derived and not stored, selling or transferring the LabNFT moves ownership of the data room to the new holder in the same transaction, and the previous holder's owner-level access ends with it.

One role sits outside a Lab's own hierarchy. The resolver administrator, a protocol Safe, can grant or revoke roles on any Lab and passes every role check, as a recovery and support path (Section~\ref{sec:trust}).

\subsection{Grants}

A grant is keyed by the Lab's OCL ID and the member's address, and stores three fields:

\begin{itemize}
  \item the \para{role}, Contributor or Viewer;
  \item an optional \para{expiry} timestamp, after which the grant stops passing checks without any further transaction;
  \item an \para{agent flag}, which records whether the member is an AI agent or a person.
\end{itemize}

The owner calls \code{grantRole(oclId, account, role, expiry, isAgent)} to add a member, and \code{revokeRole(oclId, account)} to remove one. To make routine administration cheap, an active Contributor may invite and remove Viewers, but within a Lab only the owner can appoint or remove Contributors. Lowering a member's role is treated as an owner-level action, so a Contributor cannot strip a peer by granting them Viewer. Before accepting a grant the contract validates the OCL ID: its version and namespace bytes, that the embedded account has code, and that the LabNFT's canonical account for the embedded token ID equals the embedded address.

Every grant emits \code{RoleGranted} with the Lab, the member, the role, the expiry, the agent flag and the address that made the grant. Every revocation emits \code{RoleRevoked} with the address that made it. A Lab's history of explicit grants, including who admitted each agent, can therefore be reconstructed from the event log. Effective membership at a given time also depends on grant expiry and on LabNFT ownership, both of which are readable from the chain. The contract deliberately has no enumeration functions, so membership sets are built offchain from events.

\subsection{The Access Predicate}

The single predicate \code{hasRole(oclId, account, role)} resolves the derived owner, the role hierarchy and grant expiry in one read-only call. It is the condition under which the platform releases a file's decryption key (Section~\ref{sec:data}), and the check behind every action an agent takes (Section~\ref{sec:agents}). Humans and agents pass through the same predicate, in which the role decides what a member may do and the agent flag records what kind of member it is, so that interfaces and auditors can tell the two apart.

\section{AI Agents as Team Members}
\label{sec:agents}

AI agents now generate hypotheses, analyse data and draft findings \citep{lu2024aiscientist,gottweis2025coscientist,boiko2023autonomous}, and a recent proposal for an economy of AI scientists calls for agent identity and trust infrastructure, defined access permissions, and attribution of every action to the human or AI scientist that took it \citep{tomasev2026agentic}. A Lab treats an agent as a member of the team in the same sense as a person. An agent has an address, holds a role on the Lab, is admitted and removed by the Lab's owner, has its work attributed to it, and spends from a budget the owner sets. This section describes how each of those is implemented.

\subsection{Design Goals}

The design follows four rules, which reflect what the literature on agent infrastructure asks for \citep{chan2024visibility,chan2025infrastructure,south2025authenticated}:

\begin{itemize}
  \item \para{Identity.} An agent is a distinct principal with its own address. It never borrows the credentials of the person who connected it.
  \item \para{Scoped authority.} What an agent may do in a Lab is decided by that Lab's owner, per Lab, as a role.
  \item \para{Revocability.} The owner can end an agent's access at any time, and access also ends when the authority behind it ends.
  \item \para{Attribution.} Every write an agent makes is recorded under the agent's own identity, together with who admitted it.
\end{itemize}

\subsection{Agent Connect}
\label{sec:agentconnect}

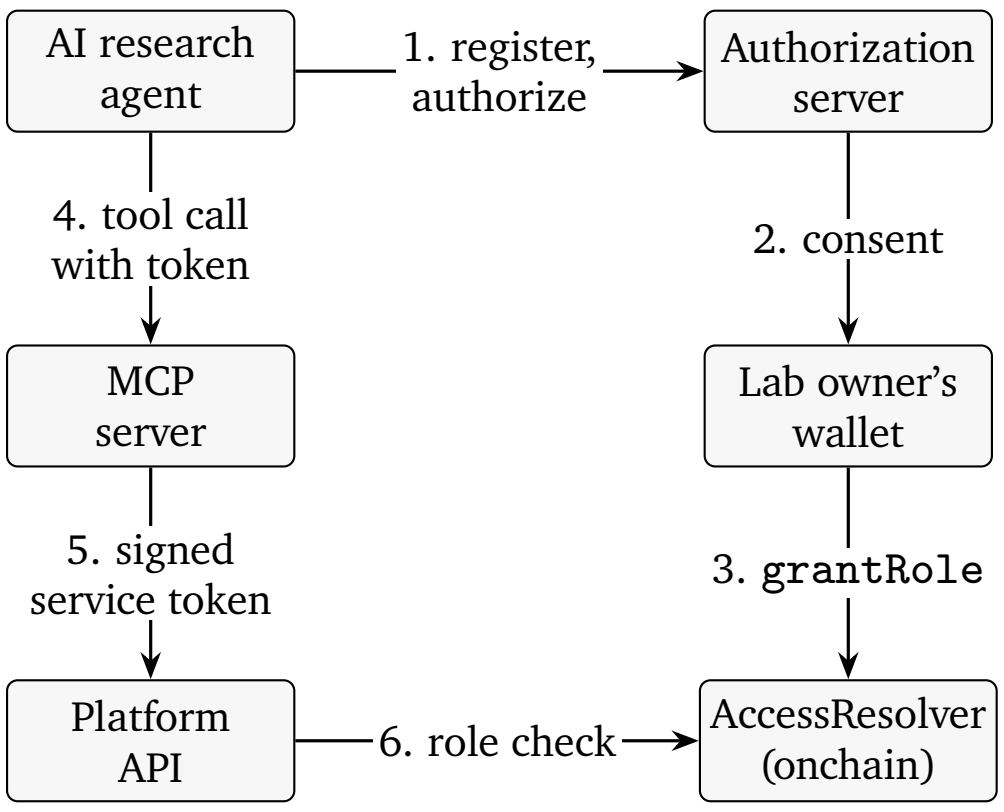
\begin{figure}[t]
\centering
\begin{tikzpicture}[
  font=\scriptsize,
  box/.style={draw, rounded corners=2pt, align=center, minimum width=19mm, minimum height=8mm, inner sep=2pt, fill=black!3},
  arr/.style={-{Stealth[length=1.8mm]}, semithick},
  lbl/.style={font=\scriptsize, fill=white, inner sep=1pt, align=center}
]
\node[box] (app) {AI research\\agent};
\node[box, right=27mm of app] (as) {Authorization\\server};
\node[box, below=14mm of app] (mcp) {MCP\\server};
\node[box, below=14mm of as] (own) {Lab owner's\\wallet};
\node[box, below=14mm of mcp] (api) {Platform\\API};
\node[box, below=14mm of own] (ar) {AccessResolver\\(onchain)};
\draw[arr] (app) -- node[lbl]{1. register,\\authorize} (as);
\draw[arr] (as) -- node[lbl]{2. consent} (own);
\draw[arr] (own) -- node[lbl]{3. \texttt{grantRole}} (ar);
\draw[arr] (app) -- node[lbl]{4. tool call\\with token} (mcp);
\draw[arr] (mcp) -- node[lbl]{5. signed\\service token} (api);
\draw[arr] (api) -- node[lbl]{6. role check} (ar);
\end{tikzpicture}
\caption{Agent Connect. Steps 1 to 3 happen once per Lab. Steps 4 to 6 happen on every tool call. In step 6 the API reads the role from indexed chain state, and the release of a file key evaluates \code{hasRole} against live chain state.}
\label{fig:agentconnect}
\end{figure}

\emph{Agent Connect} is the path by which an AI research agent, one that generates hypotheses, plans and executes experiments or analyses results, becomes a member of a Lab. It consists of an OAuth 2.1 authorization server and a remote MCP server \citep{mcp,oauth21}. A scientist adds the MCP server's address to the application that runs the agent and signs in once. Figure~\ref{fig:agentconnect} shows the flow.

\para{Connection.} The application discovers the authorization server from the MCP server's protected resource metadata, registers as a client, and opens the consent page. The scientist signs in, picks a Lab they own and a role (Viewer or Contributor), and accepts the terms. The authorization server creates an agent record and an address for the agent. It keeps one address per scientist and application, so connecting the same application to a further Lab reuses the address. The scientist's own wallet then sends \code{grantRole} for that address with the agent flag set. Only when the grant has been observed onchain does the server complete the flow and issue tokens: an access token that lives for 600 seconds and is valid only for the MCP server, and a refresh token that lives for 90 days and is replaced on every use. If the scientist abandons the flow after the grant transaction, the grant remains onchain until it is revoked.

The consequence is that an agent's membership is created by the same onchain transaction as a person's. The platform cannot admit an agent to a Lab on its own. It can only prepare the agent's address and wait for the owner's grant. Table~\ref{tab:agentstages} summarizes the life of a connection.

\begin{table}[h]
\centering\small
\begin{tabularx}{\linewidth}{@{}L{20mm}Y@{}}
\toprule
Stage & State or decision \\
\midrule
Consent & The scientist selects a Lab and a role. \\
Grant & A transaction from the scientist's wallet records the agent's role onchain. \\
Observation & The platform observes the grant and completes token issuance. \\
Tool call & The MCP server validates the token. The API checks the requested operation against the consented role and indexed role state. \\
Exit & An onchain revocation, an expiry or a loss of the granter's authority ends the connection. \\
\bottomrule
\end{tabularx}
\caption{Stages of an agent connection.}
\label{tab:agentstages}
\end{table}

\para{Agent identity.} The agent's address is an identifier and not a signing key. The platform creates it under a policy that permits no signatures, binds that policy at creation and verifies it before use, and the authorization server holds no key for it. Everything the agent may do comes from the role that the Lab's owner grants to that address from their own wallet, and the owner can revoke that role at any time.

\para{Tools.} A connected agent has seven tools. Two report on the agent itself and look up a Lab. Two list and read data room files, and require Viewer. Three upload files, and require Contributor: one uploads a file, one finishes a large public upload, and one opens a file picker in the host application so that the scientist can upload a file from their own device. A read decrypts the file in memory for the agent and never returns the file's key. A separate public endpoint requires no sign-in and carries no Lab role. It offers five read-only tools over public data: the list of Labs, a Lab's summary, the Labs in each therapeutic field, a Lab's recent data room activity and the price history of a Lab's token.

\para{Authorization on every call.} The MCP server validates the access token, then signs a short-lived service token with a key held in a hardware-backed key management service and calls the platform API. The API verifies that token and checks the agent address's role on the Lab from indexed chain state. The agent's effective role is the lower of the role the scientist consented to and the role the address holds onchain. Each role maps to a fixed list of API operations: a Viewer can request decryption of a file key and nothing else, and a Contributor can also create file keys and write files.

\subsection{Revocation}

An agent loses access to a Lab in three ways:

\begin{itemize}
  \item the owner revokes its role, as can a Contributor for a Viewer agent or the resolver administrator, observed as \code{RoleRevoked};
  \item the grant expires;
  \item the person who granted the role, recorded in \code{RoleGranted}, loses the authority that the grant depended on. For a Contributor agent that person must still own the Lab, and for a Viewer agent a Contributor role suffices. A transfer of the LabNFT is the main case. The previous owner stops being the owner, so the agents they connected lose access to the Lab and to every Lab nested beneath it. The one exception is a Viewer agent whose granter still holds a Contributor role on the Lab. It stays connected until the new owner revokes the agent or its granter, which the new owner can do as soon as the transfer is confirmed.
\end{itemize}

The platform applies a role revocation or a transfer when it indexes the event, without waiting for a call from the agent, and repeats the check on every tool call. An expired grant is refused at the next tool call. A scientist ends an agent's access by revoking its role in the Lab's member list. When an agent loses its last Lab, its refresh tokens stop working and the application has to sign in again. The third of these means that an agent's access never outlives the authority of the person who admitted it. This keeps the agent's authority tied to a human delegator, in the spirit of the authenticated delegation argued for by \citet{south2025authenticated}.

\subsection{Attribution}

Every data room write records the authenticated caller as a DID of the form \code{did:ethr:<address>}. The value is set by the platform from the verified caller and cannot be supplied by the client. For an agent, the caller is the agent's own address, so a file version written by an agent is distinguishable from one written by the scientist who connected it. Joined with the onchain grant, each agent-written file version can be traced to the agent, to the Lab role it held, and to the person who admitted it. The Lab's member list and file history show both.

\subsection{Budgets and Payments}
\label{sec:budgets}

Research costs money: an agent that designs an experiment may need to pay a laboratory service provider to run it. A Lab's owner can give an agent a \emph{budget}, a funded account dedicated to that agent with rules the owner chooses.

\para{Creating a budget.} A budget names the payees it can pay, sets a limit per payment, and is funded from the Lab account through the account's \code{execute} path. An agent can also ask for a budget, in a request that states the purpose, the payees and the limit, and can itemize the costs. The request arrives in the owners' inbox, where an owner turns it into a budget with the limit and payees they choose, or declines it.

\para{Spending.} A payment within the per-payment limit to an approved payee is made on the budget's own authority. Both conditions are enforced by the signing policy of the account that holds the budget, and are not merely checked by the application. Any other payment is sent for approval and moves only when the Lab's treasury managers approve it. These are the owner and any members the owner has appointed. A payment from the Lab account itself, including the funding of a budget, needs the owner's authority, and for a Lab held by a multisignature wallet the wallet's threshold applies. A budget can never spend more than its balance, which is the structural bound on what an agent can lose.

\para{Paying providers.} Providers that charge per request use x402 \citep{x402}. The agent passes the provider's payment demand to its budget, which signs a USDC transfer authorization for exactly that amount to exactly that receiver, provided the amount is within the limit and the receiver is on the budget's payee list.

\para{Control.} The owner can top up, freeze, unfreeze or remove a budget at any time. What remains on a removed budget returns to the Lab account. Budget payments are read from the chain and listed in the Lab's activity alongside its other transfers.

Separately, the platform's API accepts x402 payment per request from any wallet. The paying address is treated as the caller, and the caller's role on the Lab applies as in Section~\ref{sec:access}.

\subsection{Threats Specific to Agents}

Agents read content that people and other agents wrote, and that content can carry instructions \citep{greshake2023indirect}. The design assumes an agent may be manipulated and limits what a manipulated agent can do. Its authority is bounded by its role and its budget, uploads are marked as destructive operations, a hint on which a host application can ask the scientist for confirmation, decryption keys never leave the server, access tokens are valid for one audience only, and the service token cannot be used to reach operations outside the role's fixed list. The platform's threat model for Agent Connect enumerates thirteen threats and pins each to tests.

\section{Nested Labs}
\label{sec:nested}

A Lab account can hold any ERC-721 token, including another Lab's NFT. When it does, the second Lab is a \emph{child} of the first. This gives research programmes a natural structure: a parent Lab for the programme, with a child Lab per project, each with its own identity, data room, team and budgets. A child can be transferred out of the tree with a single NFT transfer and takes all of that with it.

Nesting needs no contract change, because it follows from the ownership model of Section~\ref{sec:primitive}: the controller of the child is the owner of its NFT, and that owner is the parent's account.

\para{Authority through the tree.} The role system resolves ownership recursively: to decide whether an address is an owner of a Lab, the AccessResolver asks the Lab account for its owner. If that owner is itself a contract with an owner, such as a parent Lab's account, it continues upward, to a maximum depth of ten. The person who holds the root Lab's NFT is therefore an owner of every Lab beneath it. They can grant and revoke roles on any descendant and pass every role check there. Authority does not flow sideways or downward by role: a Contributor on a parent Lab has no rights in its children unless granted them.

\para{Guards.} As described in Section~\ref{sec:transfer}, both the LabNFT and the account reject any transfer that would place a Lab's NFT in its own account. The platform's indexer derives each Lab's ancestry with a recursive query that carries a cycle guard and the same depth limit of ten, and labels any lineage that fails either check, so that a malformed tree is detected and never treated as valid ownership. A Lab with a flagged lineage gets no derived owner. Onchain, the resolver's owner check stops at the same depth, and an address beyond it is not treated as an owner.

\para{Agents and budgets in a tree.} Revocation follows the tree. When the platform indexes a transfer, it disconnects agent grants whose granter has lost the required authority (Section~\ref{sec:agents}), and the same cascade covers Labs nested beneath a transferred parent. Budgets are available to a child Lab on the same terms as to its root.

\section{Data and Provenance}
\label{sec:data}

A Lab's files live offchain, in a data room on a platform built on Open Data Fabric \citep{odf}. The chain holds the facts that decide who may read them and that tie them to the Lab. This follows the established pattern of using a ledger to manage access permissions over data that is held offchain \citep{zyskind2015decentralizing,azaria2016medrec,maesa2017blockchain}.

\para{Encryption.} Each private file is encrypted on the client with AES-256-GCM under its own data key. The data key is wrapped by a key management service and stored, wrapped, beside the file together with the access conditions under which it may be released. This is envelope encryption: the service that holds the wrapping key never sees the file, and the storage layer never sees a usable key. Encryption applies to a file's content. Its name, description, tags and searchable text stay readable, so that a private file can be listed and found.

\para{Release of keys.} To read a file, a member asks the platform to unwrap its data key. The platform evaluates the file's stored access conditions against live chain state, typically \code{hasRole} for the Lab at the Viewer level, and fails closed. A revoked or expired role therefore stops decryption at the next request, with no change to any file. Threshold-custody designs such as CALYPSO \citep{kokoris2020calypso} remove the single key holder at the cost of a committee. Moving key release to such a scheme is planned (Section~\ref{sec:future}).

\para{Linking data to the Lab.} A data room is identified by a DID, and the DID registry of Section~\ref{sec:identity} binds that DID to the Lab's OCL ID under co-attestation. Anyone can verify from the chain which data room belongs to which Lab, and can follow the versioned lineage if the link changes.

\para{What is recorded where.} Table~\ref{tab:records} summarizes the division. The chain records identity, membership and configuration. The data platform records the content history: each file version, its author as a \code{did:ethr} identifier set from the authenticated caller, and its encryption metadata, in an append-only, hash-linked metadata chain in the manner of ledger-anchored provenance systems \citep{liang2017provchain}. Together they let an evaluator reconstruct who was on a Lab's team at any time, who or what wrote each file version, and under whose authority.

\begin{table}[h]
\centering\small
\begin{tabularx}{\linewidth}{@{}L{25mm}Y@{}}
\toprule
Where & What \\
\midrule
LabNFT & Mint, transfers, \code{OclIdentityCreated} \\
Lab account & Executions, module installs and removals, state counter \\
DID registry & \code{DidLinked}, \code{DidDeactivated}, with proofs \\
AccessResolver & \code{RoleGranted}, \code{RoleRevoked}, with the granting address and agent flag \\
Data platform & File versions, author of each version, encryption metadata \\
\bottomrule
\end{tabularx}
\caption{What is recorded onchain (first four rows) and in the data platform.}
\label{tab:records}
\end{table}

\section{Deterministic Cross-Chain Deployment}
\label{sec:determinism}

A Lab's identity should not depend on which chain it is observed from, so the protocol makes the address of every deployed unit deterministic. Nine of the twelve onchain units are deployed with CREATE2 through the canonical deterministic deployment proxy \citep{ddp} with fixed salts and initialization code. The remaining three (the implementation, beacon and router that the factory creates internally) are created inside the factory's own deployment transaction, at addresses fixed by the factory's deterministic address and its deployment nonces, and are therefore equally reproducible.

Role addresses are baked into initialization code, so a wrong constructor parameter would move a contract to a different address. The deployment tooling therefore validates every role parameter and refuses to complete unless every contract lands on its computed address. A committed manifest pins the predicted address set, and a guard test pins the creation bytecode hash of all ten deployable contracts in the repository, so an inadvertent source or compiler change cannot silently shift addresses.

Governance follows the same rule, in that the protocol's Safe multisignature wallets are deployed through a dedicated script that reproduces identical addresses on every EVM chain, so even the owners baked into initialization code do not vary by chain.

On the two live chains, the four contracts without constructor arguments (the root validator, the attestation registry, and the implementations of the LabNFT and the DID registry) occupy identical addresses on Base mainnet and Base Sepolia. The contracts that embed roles differ between those two chains only because the test network uses non-production role holders by design. The account derivation itself is covered by tests that hold account addresses invariant across simulated chain IDs.

The identity model depends on this determinism, since the OCL ID contains no chain ID (Section~\ref{sec:oclid}) and the account address is reproducible on any EVM chain, so that a Lab's identity is reserved across the ecosystem from the moment of its creation. In release v0.1.0, authoritative ownership resolution is anchored to a single canonical chain, Base (chain ID 8453). The account refuses to resolve ownership for any account whose bytecode-bound token chain ID differs from the canonical one, failing loudly in preference to risking a stale or divergent owner. Deployments today are Base mainnet and Base Sepolia. Version 3 of the AccessResolver, which carries the Lab role interface, is deployed on the same two networks. The version 2 deployments on Ethereum mainnet and Sepolia expose signer predicates and predate the Lab role interface. Extension to further EVM networks is a designed capability and not yet a deployed fact (Section~\ref{sec:future}).

\section{Security Model}
\label{sec:security}

\subsection{Trust Assumptions}
\label{sec:trust}

Onchain Labs is a governed protocol, and this section states what each governance role can do. On Base mainnet all ongoing governance and administrative privileges are held by Safe multisignature wallets. The operational relayer and the co-attestation signing keys are separate holders, listed in Table~\ref{tab:trust}. The deploying account retains no privilege after deployment.

\begin{table*}[t]
\centering\small
\begin{tabularx}{\textwidth}{@{}L{42mm}L{58mm}Y@{}}
\toprule
Role (mainnet holder) & Power & Bound \\
\midrule
Beacon owner (Safe, 3 of 5) & Upgrade the implementation of all accounts in one transaction. Rotate the trusted attester set. & Unlimited over account logic. \\ \addlinespace
Module attester (Safe, 2 of 3) & Attest and revoke modules, gating what can be installed and what keeps running. & Cannot touch accounts directly. Acts only through the attestation gate. \\ \addlinespace
LabNFT admin and upgrader (Safe, 3 of 5) & Upgrade the NFT contract. Set the metadata address and mint fee. Withdraw mint proceeds. & Mint fee capped at 1 ETH. Cannot reassign token ownership within the deployed logic. \\ \addlinespace
DID registry admin and upgrader (Safe, 3 of 5) & Pause linking. Register verifiers. Rotate the relayer. Upgrade, preserving the signing domain. & Cannot forge links within the deployed logic and registered verifier set. \\ \addlinespace
Co-attestation verifier admin (Safe, 2 of 3) & Rotate either or both co-attestation keys. & Rotations emit events, so a change of keys is publicly observable. \\ \addlinespace
DID relayer (smart account) & Submit link requests. & Cannot forge. Every request must pass co-attestation. The worst case is censorship by inaction. \\ \addlinespace
Co-attestation attesters (Kamu key and Molecule key) & Jointly approve DID links. & Neither alone suffices at link time. Keys are distinct and rotatable. \\ \addlinespace
Resolver administrator (Safe) & Upgrade the AccessResolver. Administer roles on any Lab and pass role checks, as a recovery and support path. & Every grant and revocation it makes emits an event naming it. \\ \addlinespace
Platform operator (Molecule) & Operate the authorization server, the API, the key management service that wraps data keys, and the custody of agent and budget accounts. & Cannot grant a role on a Lab. Budget spending is bounded by policy and by balance. \\ \addlinespace
\bottomrule
\end{tabularx}
\caption{Governance and operator roles, their powers, and the bounds on them.}
\label{tab:trust}
\end{table*}

The dominant trust assumption is the beacon owner, because a beacon upgrade replaces the logic of every Lab at once. That is what makes fleet-wide security fixes possible, and it is why the role is held by the protocol's highest-threshold multisignature wallet. Users of the system trust Molecule's governance for upgrades and module curation, and trust Molecule as operator of the offchain platform for key release and agent custody. Module curation is single-party by design, as with a curated application store: a Lab's owner relies on Molecule's review of a module and still chooses whether to install it.

\subsection{Protocol-Level Safeguards}

The account-level safeguards were introduced in context above:

\begin{itemize}
  \item one-shot initialization gated by the factory, and a sentinel-guarded implementation (Section~\ref{sec:upgrade});
  \item a sealed root validator and live owner resolution (Section~\ref{sec:validation});
  \item executor-owner binding and attestation checks at every dispatch (Sections~\ref{sec:attestation} and~\ref{sec:binding});
  \item the state counter and self-ownership prevention (Section~\ref{sec:transfer});
  \item rejection of direct calls on bare logic contracts and enforcement of the canonical chain (Sections~\ref{sec:upgrade} and~\ref{sec:determinism}).
\end{itemize}

Beyond these, the contracts follow a uniform discipline against the well-known classes of contract vulnerability \citep{atzei2017survey,luu2016making}: checks, effects, then interactions, with replay nonces consumed before external verifier calls; custom errors with diagnostic parameters; set-once wiring for every identity-critical pointer so the resolution path cannot drift after deployment; and namespaced storage slots with reserved gaps in the upgradeable contracts, so future implementations cannot collide with existing state, a failure mode documented at scale by \citet{ruaro2024nottype}.

\subsection{Audit}
\label{sec:audit}

The full account contract set, twenty source files, was audited by Cyfrin in an eight-day manual review \citep{cyfrin}. The scope covers the account and its executor, selector and validation managers, the factory, router and beacon, the root validator, the LabNFT, the derivation configuration, the ERC-6551 registry, the module attestation registry and its adapter, the DID registry and its co-attestation verifier, and five libraries. The review was of revision \code{4fb77ceee047} and the fixes are at revision \code{ca9817e69e50}. The AccessResolver and the offchain platform were outside its scope. The audit produced 36 findings: 1 critical, 2 high, 4 medium, 11 low, 13 informational and 5 on gas use. All critical, high and medium findings are resolved. In total 34 of 36 are resolved and 2 are acknowledged, one low and one informational, both concerning defensive dead code kept deliberately. The critical finding was the executor backdoor before a sale described in Section~\ref{sec:binding}. Its fix, executor-owner binding, is part of the deployed design. The fixed source is tagged in the source repository \citep{oclrepo}, the contract sources are unchanged since that tag, and the verified Base mainnet bytecode corresponds to the audited and fixed source.

\subsection{Testing}

The account repository maintains a test suite of 29 files and over 500 test functions in four layers: unit tests over every contract; property-based fuzz suites over OCL ID derivation, the LabNFT, router dispatch, the DID registry's input space and co-attestation verification; nine stateful invariants, among them OCL ID consistency across all resolution surfaces, DID lineage integrity, request ID consumption and module lifecycle consistency, run at depth 500 with 256 runs in continuous integration; and integration tests that drive the full stack through the real EntryPoint with signed UserOperations, including sponsored flows. The test base reconstructs the ERC-6551 initialization code byte for byte to verify account addresses from first principles.

The AccessResolver has 79 unit tests and 23 fork tests of its upgrade. The Agent Connect servers and the nested Lab lineage are covered by several hundred further tests in the platform repository, and each of the thirteen threats in the Agent Connect threat model is pinned to tests.

\section{Deployment and Evaluation}
\label{sec:evaluation}

\subsection{Deployment}

The account contracts, release v0.1.0, have been live on Base mainnet (chain ID 8453) since 30 June 2026: twelve units at deterministic addresses, verified on the block explorer. The factory was deployed in block 48,010,626, and the sources of the factory, the account implementation and the root validator are also verified on Sourcify \citep{oclfactorysource,oclaccountcode,oclvalidatorcode}. A parallel deployment of the same audited code runs on Base Sepolia with test role holders. The AccessResolver's role system is live on both networks. Agent Connect runs in production against Base mainnet, with staging and sandbox environments against Base Sepolia. On 1 December 2026 the LabNFT contract on Base mainnet reported a total supply of 273 tokens. Table~\ref{tab:addresses} lists the main addresses.

\begin{table*}[t]
\centering\small
\begin{tabular}{@{}ll@{}}
\toprule
Contract & Address on Base mainnet \\
\midrule
OnChainLabFactory & \code{0xECdF4f05384056507485C90aeAb0a83268760D6E} \\
LabNFT (proxy) & \code{0x9F96027eeAFb9ad5F2b5d7043B36Ee96B2EeBE92} \\
OnChainLab implementation & \code{0x92EC7636Dc0994a1c686025362a5B98bb142fA01} \\
OnChainLabBeacon & \code{0x45C763FD90bB835952856bEA6D7DBdc685f68cBc} \\
OnChainLabRouter & \code{0x1e3787bC9B2E6D7763de1DcCF10E9d062f3b43bF} \\
ERC7484Registry & \code{0x1Ab5Ba4300613F7346835b2BE7E2D10Ce6125eF5} \\
RootValidator & \code{0xb31d39ECc0cb26478E258C8f7e9C906115f494f6} \\
OclDerivationConfig & \code{0x7878be3FF512fB3BfEcF6050020fBFaf442d9cdf} \\
MoleculeOclDidRegistry (proxy) & \code{0x6cd3Cf3c34a18Bf48F90590c3a57708F175b2eE3} \\
OdfCoAttestVerifier & \code{0x5a7a22bbad7B8B3c91EdB7FC2Af2DE5de9060D8B} \\
AccessResolver (proxy) & \code{0x89a14Be8f7824d4775053Edad0f2fA2d6767b72B} \\
\bottomrule
\end{tabular}
\caption{Deployed contract addresses on Base mainnet. The implementation, beacon and router addresses follow from the factory address and its first three creation nonces.}
\label{tab:addresses}
\end{table*}

\subsection{Gas Cost}
\label{sec:gas}

Table~\ref{tab:gas} gives gas measurements from the repository's snapshot tests (Solidity 0.8.33, compiled through the intermediate representation with 200 optimizer runs) \citep{oclrepo}. Each figure is the gas consumed by the named operation inside one test, on a fork of the Sepolia test network at block 9,628,905.

\begin{table}[h]
\centering\small
\begin{tabularx}{\linewidth}{@{}Yr@{}}
\toprule
Operation & Gas \\
\midrule
Account creation and initialization & 214,497 \\
UserOperation execution, single call & 120,613 \\
Direct \code{execute} by owner & 63,696 \\
First DID link, co-attested & 200,821 \\
DID rotation & 132,269 \\
Full Lab provisioning: mint, account and two DID links, batched & 834,835 \\
\bottomrule
\end{tabularx}
\caption{Gas cost of the main operations.}
\label{tab:gas}
\end{table}

\para{Comparison with existing accounts.} To place these figures, two of the operations, account creation and a direct call by the owner, were measured in the same test environment on two widely deployed account systems, calling their existing deployments on the fork: Tokenbound's AccountV3, a production ERC-6551 account \citep{tokenboundv3}, created through the canonical registry and initialized through its proxy, and a Safe v1.4.1 with one owner and a threshold of one \citep{safe}, created through its proxy factory. The executed call is identical in all three cases, a call carrying 1 wei to a test contract that writes one storage slot, and in all three it is authorized by the owner as the direct caller with no signature recovery. Table~\ref{tab:baseline} gives the results.

\begin{table}[h]
\centering\small
\begin{tabularx}{\linewidth}{@{}Yrr@{}}
\toprule
Account & Creation & Owner call \\
\midrule
Onchain Lab & 214,497 & 63,696 \\
Tokenbound AccountV3 & 105,697 & 63,494 \\
Safe v1.4.1, one owner & 241,443 & 66,091 \\
\bottomrule
\end{tabularx}
\caption{Gas cost of account creation and of one owner-authorized call, against two baselines. The NFT mint is excluded for both token-bound accounts. The Safe has one owner and a threshold of one. Measurements exclude the base cost of a transaction and rollup data fees.}
\label{tab:baseline}
\end{table}

Creating a Lab costs about twice as much as creating the Tokenbound account and about 11\% less than creating a single-owner Safe. The difference from the Tokenbound account is paid once per Lab and buys the initialization of the modular account: the module registry reference, the sealed root validator, and the check of the derived OCL ID. For calls, the upgrade pattern adds one \code{delegatecall} and one beacon read to every call into an account. Even so, an owner call through a Lab costs only 202 gas more than through the Tokenbound account, under 0.4\%, and about 4\% less than through the Safe.

Role checks are read-only calls and cost no gas when made offchain, as they are for key release and for agent authorization.

\subsection{Agent Authorization Path}
\label{sec:agentpath}

The agent path is bounded by short lifetimes and re-evaluated on every call: access tokens live for 600 seconds, refresh tokens for 90 days with rotation on every use, and each tool call is allowed 25 seconds. A connection as a whole lasts at most 365 days before the scientist must sign in again.

\subsection{Scope of the Evaluation}
\label{sec:limitations}

The scope of the evaluation is as follows.

\begin{itemize}
  \item The gas figures are test measurements of a region of one test execution on a fork. They exclude the base cost of a transaction and the data fee a rollup charges, and they were not sampled from mainnet transaction receipts.
  \item The baseline comparison covers account creation and one owner-authorized call on two systems. It does not compare the UserOperation path, does not include other ERC-7579 accounts, and uses a single-owner Safe, which is the cheapest Safe configuration. DID linking has no counterpart in the baselines.
  \item The agent path is not measured, and the bounds stated in Section~\ref{sec:agentpath} are configuration values.
\end{itemize}

\section{Related Work}
\label{sec:related}

Among work on smart accounts, \citet{wang2023account} analyse account abstraction and its security properties. Usability studies show that key management is a persistent obstacle for users \citep{eskandari2015keys}, smart contract wallets such as SmartOTPs move authorization logic from a single raw key into contract code \citep{homoliak2020smartotps}, and recent work on delegated accounts documents new phishing risks when an externally owned account delegates to contract code \citep{qi2025eip7702}. Safe \citep{safe} is the most established multisignature smart account, and the Safe\{Core\} protocol \citep{safecore} proposes modular accounts whose modules are admitted through registries. Onchain Labs differs from Safe at the root, in that a Safe's identity attaches to a signer-set contract that cannot itself be traded, whereas a Lab's identity attaches to an account whose control is an NFT, which can be transferred, listed and held in escrow as a unit. General-purpose ERC-7579 accounts offer richer module surfaces, including installable validators, hooks and batch execution, under trust chosen by the user. Onchain Labs trades that breadth for a sealed authorization root and module trust curated by governance, a posture suited to accounts that hold long-lived project assets for owners who are not security experts.

The ERC-6551 reference implementation \citep{tokenbound} established token-bound accounts and their registry. Onchain Labs builds on that registry and extends the account with ERC-4337 validation, ERC-7579 modularity, the identity layer and team roles, none of which the reference account provides. Studies of the NFT ecosystem \citep{das2022nft,wang2021nft} document security weaknesses in marketplaces and in how token assets are stored, to which an account controlled through an NFT is also exposed. The state counter and executor-owner binding of Section~\ref{sec:transfer} address the sale-time risks specific to an account that is sold through its token.

Large-scale measurements of upgradeable contracts show that proxy-based upgradeability is widespread and carries security issues of its own \citep{bodell2023proxy}, that about half of upgradeable proxies are controlled by a single externally owned account \citep{salehi2022notsoimmutable}, and that storage collisions between contracts sharing storage are a recurring vulnerability \citep{ruaro2024nottype}. The router and beacon arrangement here keeps the standard minimal proxy, concentrates the upgrade authority in one place, and states that authority openly in the trust model.

Surveys of self-sovereign identity \citep{muhle2018ssi,soltani2021ssi} describe its building blocks, among them identifiers, authentication and verifiable claims or credentials. Registry-based DID methods typically bind identifiers to keys or to self-asserted claims. The registry presented here binds DIDs to derived accounts, with validation of the canonical derivation and co-attestation by two parties, and favours institutional verifiability over self-sovereign flexibility. Using a ledger to manage permissions over offchain data dates to \citet{zyskind2015decentralizing} and MedRec \citep{azaria2016medrec}, with access control policies published on the ledger by \citet{maesa2017blockchain} and threshold management of secrets by CALYPSO \citep{kokoris2020calypso}. Our contribution is to tie the permission subject to a transferable, nestable account and to admit agents under the same predicate as people.

Blockchain-anchored provenance \citep{liang2017provchain} and blockchain projects for open science \citep{leible2019openscience} precede the DeSci movement, for which \citet{ding2022desci} give a reference model and \citet{weidener2024desci} a definition and guiding principles. Earlier DeSci infrastructure tokenizes individual pieces of intellectual property. A Lab makes the project, not the single asset, the primary unit. It is an account that can own such tokens alongside funds and any future asset type, with the project's data linked to it by identifier, so the assets a project accumulates are organized under one persistent identity whether or not they are tokenized today.

Agents that run parts of the research loop are now well documented \citep{boiko2023autonomous,lu2024aiscientist,gottweis2025coscientist,weidener2026rethinking}, as are platforms where many agents collaborate \citep{weidener2026agentonly}. \citet{chan2024visibility} argue for agent identifiers and activity logs, and \citet{chan2025infrastructure} for shared infrastructure that attributes agent actions and shapes agent interactions. \citet{south2025authenticated} propose authenticated delegation that extends OAuth 2.0 and OpenID Connect, which is the closest prior work to Agent Connect. Our design adds an onchain role grant by the resource owner as the root of the delegation, so that revocation and audit do not depend on the authorization server alone. \citet{tomasev2025virtual} and \citet{tomasev2026agentic} describe economies of agents, the latter for scientific discovery, and call for infrastructure that establishes identity, trust and accountability. The role, attribution and budget mechanisms of Sections~\ref{sec:access} and~\ref{sec:agents} are a deployed instance of such infrastructure for one setting. Work on prompt injection \citep{greshake2023indirect}, on the security of MCP \citep{hou2026mcp} and on x402 payments \citep{wang2026x402} informs the bounds we place on agent authority.

\section{Discussion}
\label{sec:discussion}

\subsection{A Worked Handover}
\label{sec:workedhandover}

We return to the two laboratories of the introduction. The outgoing laboratory owns a Lab that holds the unpublished analysis in its data room, and has connected an agent with Viewer access. It transfers the LabNFT to the incoming laboratory. The incoming team wants to establish three facts. Which address can now operate the account? Which data room held the analysis at the time of transfer? Can the outgoing team's agent still retrieve a file? Each is decided at a different point in the system.

\para{Account control.} The relevant state is ownership of the LabNFT. From the block in which the transfer is confirmed, the account resolves its owner to the incoming team's address. The outgoing owner's UserOperation signatures stop validating (Section~\ref{sec:validation}), and any executor module the outgoing owner installed is refused at dispatch (Section~\ref{sec:binding}). The incoming team compares the state counter with the value it recorded at inspection to confirm that nothing was executed in between (Section~\ref{sec:transfer}).

\para{Data room identity.} The relevant state is the registry link in effect at that block. A transfer does not touch it. The Lab keeps its OCL ID, and the DID registry still binds that identifier to the same data room, with the full lineage readable if the link was ever replaced (Section~\ref{sec:identity}). The data platform supplies the file history for that room, in which each version carries the address that submitted it (Section~\ref{sec:data}).

\para{The agent's access.} Here there are two decision points. When the platform indexes the transfer, it reads every active agent grant on the Lab, and on Labs nested beneath it, and disconnects those whose granter no longer holds the required authority. Each later tool call repeats the check against indexed state, and a private file read also evaluates the file's stored conditions against live chain state. The outcome depends on what authority the granter keeps. If the person who connected the agent holds no role on the Lab after the transfer, the platform disconnects the agent when it indexes the transfer, and the agent's next request is refused. If that person still holds a Contributor role, the connection continues, because a Contributor may grant Viewer access. The incoming team ends it by revoking the agent or the Contributor, which it can do as soon as the transfer is confirmed. A Contributor agent is always disconnected, because the person who connected it must still own the Lab. A transfer therefore ends owner-level authority at once, and ends each agent's access according to the remaining authority of the person who admitted it.

\para{An observed handover.} We ran this handover on the production system on Base. The owner of a Lab connected an AI application to it as a Viewer, and at 11:40:39 UTC on 23 November 2026 the agent read a private file in the data room. The owner then transferred the LabNFT, token 262, to another address and kept no role on the Lab. The transfer was included in block 61,218,937, timestamped 11:42:43 UTC (transaction \code{0x718a\ldots1b92}).\footnote{Transaction \path{0x718a1444a1846b1410a38585532e51cbe6ef00cbf2994bc934e00439885c1b92} on Base.} The platform indexed the transfer and disconnected the agent at 11:42:48 UTC, within six seconds of the block's timestamp and without any request from the agent, recording that the person who granted the role had lost the authority behind it. The agent's next request for the same file, at 11:44:12 UTC, was refused with the error \code{AGENT\_NOT\_CONNECTED}, as was a request for its own identity. The platform returns this error only to a request whose access token has passed validation, and rejects an expired token earlier with a different error, so an expired credential does not explain the refusal. The time of the first read is the client's record, and the times of the disconnection and the refusal are from the platform's logs.

Throughout, \emph{owner} means the address that holds the LabNFT. An external agreement over the data or intellectual property can refer to that address and to the transfer transaction. From the confirmed transfer onward, every release of a file key is decided against the roles then in effect.

\subsection{When Does a Shared Ledger Help?}

A conventional project repository can assign roles, retain earlier versions and transfer administrative control. Role hierarchies and provenance records already provide the vocabulary for those functions \citep{sandhu1996rbac,prov2013}. \citet{wust2018} make the availability of a trusted third party a criterion for choosing a ledger. The Lab's advantage arises when the two laboratories do not both accept the repository operator as the authority for the handover, or when a funder or an acquirer who was party to neither side needs to check. Such a reader can recover the holder of the Lab at any block and compare it with the data room link then in effect, without relying on the operator's account of the transfer.

A ledger can also preserve a project's identifier independently of its files. MedRec leaves clinical records with their providers and uses contracts to manage references and permissions \citep{azaria2016medrec}. \citet{regalia2025} draw the boundary differently for an application linked to a token, and place its code and services under confidential smart contracts. A Lab keeps research files outside the account, so that a transfer need not copy a dataset, and the two signatures on a data room link establish who approved the association.

\subsection{Which Powers Move with the Project?}

Tokenbound's AccountV3 already follows NFT ownership and supports account abstraction \citep{tokenboundv3}. Safe assigns control to owners under a signature threshold and has proposed registries for account modules \citep{safe,safecore}. What changes in a Lab is the set of decisions attached to one project identifier. The holder can transfer the account, its assets, its modules and its data room link in one transaction. Governance keeps the upgrade path, so that a defect can be repaired in every account with one action (Section~\ref{sec:trust}). A timelock on upgrades, which will give holders notice of a code change, and a narrower role for the resolver administrator are both planned (Section~\ref{sec:future}).

The file service follows the same pattern. Access to a private file is decided at each read, against the roles then in effect. Sharing responsibility for the release of a key among several parties, as in CALYPSO \citep{kokoris2020calypso}, would change who must cooperate to release a Lab's key, and is also planned.

\section{Future Directions}
\label{sec:future}

The following are designed or under design and are not part of the deployed system.

\begin{itemize}
  \item First-party executor modules are planned for treasury operations, such as milestone-based disbursement, and for session-scoped permissions that let agents act directly through the Lab account. The attestation gate means such modules can be made installable by every Lab without a protocol change.
  \item Module curation is intended to open in two steps, first by admitting further approved attesters to the beacon's set and later by opening module development to anyone in the ecosystem. Modules attested by an approved attester would remain the reviewed set, so a Lab's owner can tell a vetted module from an unvetted one.
  \item The beacon upgrade path allows future implementations to widen the validator surface, for example to multisignature or passkey validators, without disturbing existing accounts' identities.
  \item The determinism layer exists so that deployments on further EVM chains reproduce the same addresses. We plan to deploy on another chain when it offers a clear use case or a capability that benefits Labs and their users.
  \item The single key management service that wraps data keys is to be replaced with threshold custody.
  \item Governance is to be hardened with timelocks on the upgrade surfaces and with a reduction of the resolver administrator's power (Section~\ref{sec:trust}).
\end{itemize}

\section{Conclusion}
\label{sec:conclusion}

Research projects need an onchain entity that persists, can be handed over whole, can be verified from outside, and can admit both people and AI agents as members. The Onchain Lab is such an entity: a smart account bound to an NFT, in which identity and control are separated; validated and executed through the ERC-4337 pipeline; extensible through governance-attested modules whose authority is checked at every dispatch and bound to the installing owner; identified by a self-descriptive OCL ID; and connected to offchain data identities through co-attested DID links. On that account, a single role predicate governs who may read and write the Lab's data, and it applies to agents exactly as it applies to people. An agent joins through an onchain grant by the Lab's owner, acts only within its role, is cut off when the authority behind it ends, has its writes attributed, and spends from a budget with limits the owner sets. When a project changes hands, control of the account moves with the NFT in one transaction, the link to its data persists, and each agent's access continues or ends according to the remaining authority of the person who admitted it.

The composition is conservative where custody demands it, with a sealed authorization root, curated module trust and single-call execution, and it states its trust assumptions plainly. The account contracts are audited and live on Base mainnet. We hope the system is useful as a concrete reference for the identity, authorization and payment rails that proposals for agent-driven science call for.

\section*{Data and Code Availability}

The sources of the account implementation, the root validator and the factory are verified on Sourcify against the Base mainnet deployments \citep{oclaccountcode,oclvalidatorcode,oclfactorysource}. The contract source repository holds the audited source, the test suite, the benchmark tests and the gas snapshots behind Tables~\ref{tab:gas} and~\ref{tab:baseline} \citep{oclrepo}. Cyfrin publishes a summary of the audit \citep{cyfrin}, and the full report is in the source repository.

\section*{Acknowledgements}

The authors thank the Kamu team for their work on the Open Data Fabric integration that underlies the data rooms and the co-attested identity links.

\section*{Use of Generative AI}

The authors used generative AI tools from Anthropic to help draft and revise portions of the manuscript. The authors reviewed and edited the resulting text and take full responsibility for the manuscript's content.

\section*{Competing Interests}

The authors are employed by Molecule, which develops and operates Onchain Labs.

\section*{Funding}

Beyond the authors' regular salaries from Molecule, no additional funding was received for the preparation of this manuscript.

\bibliography{references}

\end{document}